\documentclass[10pt]{article}
\usepackage[letterpaper,margin=1.2in]{geometry}
\usepackage[T1]{fontenc}
\usepackage[utf8]{inputenc}
\usepackage{amsmath,amssymb}
\usepackage{graphicx}
\usepackage{booktabs}
\usepackage{url}
\usepackage[hidelinks]{hyperref}
\usepackage{caption}
\usepackage{authblk}
\newcommand{\E}{\mathbb{E}}
\newcommand{\Lb}{\bar L}
\newcommand{\Vb}{\bar V}
\newcommand{\vb}{\bar v}
\newcommand{\gb}{\bar\gamma}
\newcommand{\Lref}{L_{\mathrm{ref}}}
\newcommand{\gref}{\gamma_{\mathrm{ref}}}

\title{\textbf{The Hidden Gamma in SSIM:\\ Contrasts and Contrast Thresholds behind a Pixel-Value Metric}}
\author{Yuriy Reznik}
\affil{Massachusetts Institute of Technology\\ \texttt{yreznik@mit.edu}}
\date{}

\begin{document}
\maketitle

\begin{abstract}
\hyphenpenalty=10000
\noindent
SSIM~is computed on the pixel values, as the product of a mean factor
and a variance factor. This~paper shows what the two factors compute
in terms of the luminance of a display. The~mean factor compares the
logarithms of the mean luminances of the reference and distorted
patches. The~variance factor compares their luminance
contrasts against a \emph{contrast threshold}. The~threshold is the
constant $K_2$ of SSIM, multiplied by the gamma of the display and
divided by the mean pixel value relative to white. The~gamma is the
slope of its transfer characteristic on logarithmic axes. The~same
constant therefore sets different thresholds on different displays.
We~propose
formulas for the constants that set the same contrast thresholds on
every display: those that the constants of the SSIM paper set on an SDR
display with white at $100$~cd/m$^2$. The~formulas cover SDR displays
of any peak luminance and black level, the SMPTE ST~2084 quantizer
(PQ) and hybrid log-gamma (HLG). For~HDR content, these formulas make
SSIM significantly more accurate. On~a public set of
subjectively rated HDR images, they raise its rank correlation with
the subjective scores from $0.660$ to $0.745$ on PQ values and from
$0.654$ to $0.720$ on HLG values.
\end{abstract}


\section{Introduction}

The~structural similarity index SSIM~\cite{wang2004ssim} is one of the
most widely used measures of image and video
quality~\cite{sps2016,emmy2015,aomctc}. It~compares a reference image
with a distorted one, one patch of pixels at a time. Its~formula is
the product of two factors. The~first, which we call the mean factor,
is built from the local means of the pixel values. The~second, which
we call the variance factor, is built from their local variances and
covariance. Each~factor has a small constant, $K_1$ and $K_2$
respectively, which the SSIM paper introduces to keep the denominator
away from zero (Section~III-B of~\cite{wang2004ssim}).

A~display turns pixel values into luminance by its transfer
characteristic. For~a standard-dynamic-range (SDR) display the
characteristic is approximately a power law, whose exponent, the
display gamma, is between $2.2$ and $2.4$~\cite{bt1886,srgb}.
High-dynamic-range~(HDR) content uses other characteristics, commonly
the SMPTE ST~2084 quantizer (PQ)~\cite{st2084} or hybrid log-gamma
(HLG)~\cite{bt2100}, and displays differ in peak luminance and black
level. SSIM~is computed on the pixel values, with the same constants
for every characteristic, so its result depends on the characteristic.
For~HDR images, SSIM computed on physical luminance has a correlation
with subjective scores about $0.15$ lower than SSIM computed on the
logarithm of the luminance~\cite{hanhart2015hdr}. The~established
remedy is to re-encode the luminance with a perceptually uniform
encoding~\cite{aydin2008pu,mantiuk2021pu21} before the metric is
computed.

The~SSIM paper relates the metric to vision in qualitative terms.
It~associates its luminance comparison with Weber's law and its contrast
comparison with contrast masking (Section~III-B
of~\cite{wang2004ssim}). It~does not say which contrast, in the sense
of vision science, the metric measures, what the constants stand for,
or how both depend on the transfer characteristic. Much~has been
written about SSIM since its introduction: its multi-scale
extension~\cite{msssim2003}, its relation to the mean squared error
and the peak signal-to-noise ratio~\cite{hore2013}, its properties as a
distance~\cite{brunet2012}, its form as a comparison of local
means and deviations~\cite{reznik2023ei}, and its multi-band variant
MB-SSIM~\cite{reznik2027mbssim}. All~of this work is on pixel
values. What~SSIM computes in terms of the luminance on the display
has not been worked out.

This~paper works it out, for any transfer characteristic. Written~in
terms of the luminance, the mean factor compares the logarithms of
the mean luminances of the two patches. The~variance factor compares
their contrast patterns, the relative deviations of their luminances
from the local means, against a \emph{contrast threshold}. The~contrast
threshold is the constant $K_2$, multiplied by the \emph{point gamma}
of the display and divided by the mean pixel value relative to white.
The~point gamma is the slope of the transfer characteristic of the
display on logarithmic axes. The~same constant therefore sets
different thresholds on different displays.

We~propose
formulas for the constants that set the same contrast thresholds on
every display: those that the constants of the SSIM paper set on an SDR
display with the gamma $2.2$ and white at $100$~cd/m$^2$. The~constants are
functions of the transfer characteristic of the display, its peak
luminance and its black level. For~SDR displays with the same gamma
the formulas are exact and elementary. For~PQ and HLG they
use the point gamma, which we give in closed form. The~formulas have
no parameter fitted to HDR data. In~an implementation of SSIM only
the two constants change: they become functions of the mean pixel
value of the patch.

For~HDR content, these formulas make SSIM significantly more accurate.
On~the HDR images of a public data set of subjectively rated images, they raise
its rank correlation with the subjective scores from $0.660$ to
$0.745$ on PQ values and from $0.654$ to $0.720$ on HLG values.
This~is the level that SSIM reaches on the perceptually uniform encoding
PU21~\cite{mantiuk2021pu21}, with no re-encoding. On~the SDR images of
the data set, where only the black level of the display changes the
constants, the correlation rises by $0.005$. The~HDR images also test
the derivation. With~the mean factor switched off, SSIM with these
formulas reaches the same correlation, to within $0.003$, whether the
luminance is encoded with PQ, with HLG or with the gamma $2.2$, as the
derivation says it should. An~implementation of the formulas in C accompanies the
paper~\cite{hdrssim}.

Section~\ref{sec:ssim} recalls SSIM and the display.
Section~\ref{sec:meaning} derives what the two factors compute in
terms of the luminance. Section~\ref{sec:constants} gives the
constants, and Section~\ref{sec:impl} the implementation and the
test.

\section{SSIM and the display}
\label{sec:ssim}

SSIM~compares a reference image $a$ with a distorted image $b$ one
window at a time. The~window is an $11\times11$ Gaussian of standard
deviation $1.5$ pixels. We~call the pixels under the window at one
position a \emph{patch}, and we write $\E[\cdot]$ for the weighted
average over the patch. Let~$\mu_a$ and $\mu_b$ be the means of the
pixel values of the two patches, $\sigma_a^2$ and $\sigma_b^2$ their
variances, and $\sigma_{ab}$ their covariance, all weighted by the
window. The~SSIM metric is formula~(13) of~\cite{wang2004ssim},
\begin{equation}
\mathrm{SSIM}=
\frac{2\mu_a\mu_b+C_1}{\mu_a^2+\mu_b^2+C_1}\cdot
\frac{2\sigma_{ab}+C_2}{\sigma_a^2+\sigma_b^2+C_2}.
\label{eq:ssim}
\end{equation}
We~call the first factor of formula~(\ref{eq:ssim}) the \emph{mean
factor} and the second the \emph{variance factor}. The~first compares
the local means of the two images, and the second their deviations
from the local means~\cite{reznik2023ei}. The~constants are
$C_1=(K_1V_w)^2$ and $C_2=(K_2V_w)^2$, where $V_w$ is the pixel value
of white, $255$ for 8-bit images, and the SSIM paper sets $K_1=0.01$
and $K_2=0.03$ (Section~III-C of~\cite{wang2004ssim}). We~call these
values the \emph{original constants}.

\begin{table}[t]
\caption{The~transfer characteristic and the point gamma~(\ref{eq:lg})
of three kinds of display, with the peak luminance $L_w$, the black
level $L_b$ and the normalised pixel value $v=V/V_w$.}
\label{tab:displays}
\centering
\small
\renewcommand{\arraystretch}{2.1}
\begin{tabular}{@{}lll@{}}
\toprule
display & luminance $L=f(V)$ & point gamma $\gamma(V)$ \\
\midrule
SDR, BT.1886~\cite{bt1886} &
$L_w\Big(\dfrac{v+v_0}{1+v_0}\Big)^{\gamma_d}$ &
$\gamma_d\,\dfrac{v}{v+v_0}$ \\
PQ, ST~2084~\cite{st2084} &
$10^4\,\Big(\dfrac{u-p_1}{p_2-p_3u}\Big)^{1/m_1}$ with $u=v^{1/m_2}$ &
$\dfrac{(p_2-p_1p_3)\,u}{m_1m_2\,(u-p_1)(p_2-p_3u)}$ \\
HLG, BT.2100~\cite{bt2100}, $E'\le1/2$ &
$L_w\Big(\dfrac{E'^{\,2}}{3}\Big)^{\gamma_s}$ &
$2\gamma_s\,\dfrac{(1-\beta)\,v}{E'}$ \\
HLG, BT.2100~\cite{bt2100}, $E'>1/2$ &
$L_w\Big(\dfrac{e^{(E'-h_3)/h_1}+h_2}{12}\Big)^{\gamma_s}$ &
$\gamma_s\,\dfrac{(1-\beta)\,v}{h_1\big(1+h_2\,e^{(h_3-E')/h_1}\big)}$ \\
\bottomrule
\end{tabular}

\vspace{5pt}
\begin{minipage}{0.96\textwidth}
\footnotesize
\raggedright \relpenalty=10000 \binoppenalty=10000
SDR: $v_0=\rho/(1-\rho)$ with $\rho=(L_b/L_w)^{1/\gamma_d}$, the variable $b$ of BT.1886.\\
PQ: $m_1=2610/16384$, $m_2=2523/32$, $p_1=3424/4096$, $p_2=2413/128$,
$p_3=2392/128$.\\
HLG, for achromatic pixels: $E'=(1-\beta)\,v+\beta$ with
$\beta=\sqrt{3\,(L_b/L_w)^{1/\gamma_s}}$, $h_1=0.17883277$,
$h_2=1-4h_1$, $h_3=0.5-h_1\ln(4h_1)$, and
$\gamma_s=1.2+0.42\log_{10}(L_w/1000)$ for a peak luminance between
$400$ and $2000$~cd/m$^2$,
$\gamma_s=1.2\cdot1.111^{\log_2(L_w/1000)}$ outside this range.
\end{minipage}

\vspace{14pt}
\centering
\includegraphics[width=\textwidth]{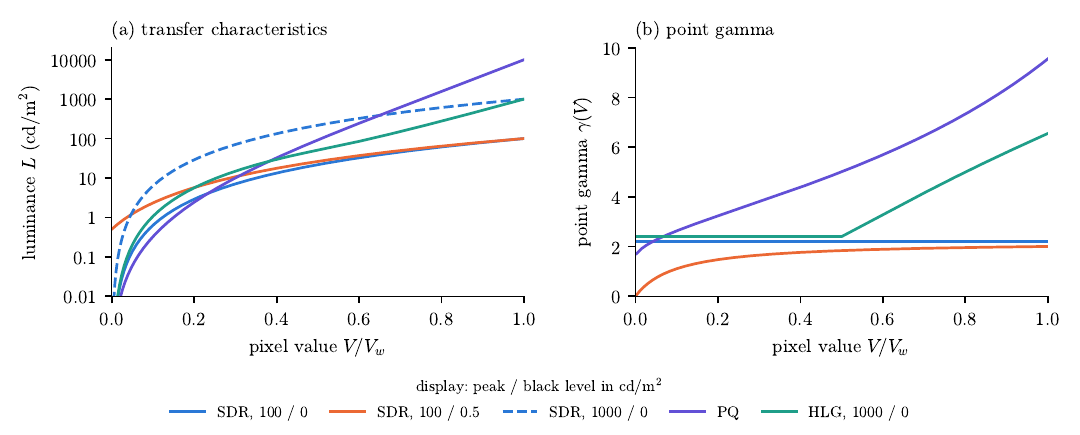}
\captionof{figure}{(a) The~transfer characteristics of five displays. (b) Their~point gammas~(\ref{eq:lg}), which coincide for the two SDR displays
without a black level. The~SDR displays have the gamma $2.2$.}
\label{fig:displays}
\end{table}

The~pixel values encode luminance. SSIM~is computed on the pixel
values, whereas contrasts and contrast thresholds are defined on the
luminance. A~display maps a pixel value $V$ to the luminance
\begin{equation}
L=f(V),
\label{eq:f}
\end{equation}
where the function $f$ is the \emph{transfer characteristic} of the
display, also called its electro-optical transfer function (EOTF).
It~contains the peak luminance of the display, $L_w=f(V_w)$, and its
black level, $L_b=f(0)$. We~describe the transfer characteristic by
its \emph{point gamma} (Section~6.3 of~\cite{hunt2004}),
\begin{equation}
\gamma(V)=\frac{d\ln f(V)}{d\ln V}=\frac{V\,f'(V)}{f(V)},
\label{eq:lg}
\end{equation}
which is its slope on logarithmic axes. A~small relative change of
the pixel value changes the luminance by $\gamma(V)$ times that
relative amount.

Table~\ref{tab:displays} gives the transfer characteristic and the
point gamma of three kinds of display. The~transfer characteristic of
an SDR display is a power law. Its~exponent $\gamma_d$, the display
gamma, is $2.4$ in BT.1886~\cite{bt1886} and about $2.2$ for
sRGB~\cite{srgb}. Without~a black level the point gamma equals the
display gamma at every pixel value. With~a black level, in the form
of BT.1886, the point gamma falls from near the display gamma at
white to zero at black. HDR~content commonly uses PQ~\cite{st2084},
which encodes absolute luminance up to $10\,000$~cd/m$^2$ and has no
parameters, or HLG~\cite{bt2100}, which depends on the peak luminance
through its system gamma $\gamma_s$ and on the black level through
its black level lift $\beta$. Figure~\ref{fig:displays} draws five
such characteristics and their point gammas.

\section{The constants as thresholds}
\label{sec:meaning}

Take~one patch of an image on the display. Let~$L_i$ be the luminance
of its pixel $i$, and let $\Lb=\E[L]$ be the mean luminance of the
patch. The~\emph{contrast pattern} of the patch is the relative
deviation of the luminance from its mean,
\begin{equation}
c_i=\frac{L_i-\Lb}{\Lb}.
\label{eq:cdef}
\end{equation}
The~contrast $c_i$ of pixel $i$ is its Weber
contrast~\cite{peli1990}, with the mean luminance $\Lb$ in place of the
luminance of a uniform background. The~standard deviation of the
pattern is the \emph{root-mean-square (RMS) contrast} of the
patch~\cite{peli1990,moulden1990,bex2002,frazor2006},
\begin{equation}
\sigma_c=\sqrt{\E[c^2]}.
\label{eq:rms}
\end{equation}

Let~$\Vb=f^{-1}(\Lb)$ be the pixel value of the mean luminance, where
$f^{-1}$ is the inverse of the transfer characteristic. The~pixel value
of pixel $i$ is $V_i=f^{-1}\big(\Lb(1+c_i)\big)$ by
formula~(\ref{eq:cdef}). The~mean of the pixel values is $\mu=\E[V]$.
Let~$\gb=\gamma(\Vb)$ be the point gamma~(\ref{eq:lg}) of the display
at the pixel value $\Vb$. For~small contrasts, the Taylor expansion of
the inverse $f^{-1}$ around the mean luminance $\Lb$ gives
\begin{equation}
V_i-\mu
=f^{-1}\big(\Lb(1+c_i)\big)-\E\big[f^{-1}\big(\Lb(1+c)\big)\big]
\approx\frac{f(\Vb)}{f'(\Vb)}\,\big(c_i-\E[c]\big).
\label{eq:expand}
\end{equation}
Here~and below, the sign $\approx$ marks an equality that holds up to
terms of second order in the contrast. The~same expansion also gives
the mean, $\mu\approx\Vb$. By~the definition~(\ref{eq:lg}) of the
point gamma, the ratio $f(\Vb)/f'(\Vb)$ is $\Vb/\gb$. The~patch
average $\E[c]$ of the contrast is zero. Formula~(\ref{eq:expand})
therefore becomes
\begin{equation}
V_i-\mu\approx\frac{\Vb}{\gb}\,c_i.
\label{eq:dev}
\end{equation}

\paragraph{The variance factor.} Let~$c_a$ and $c_b$ be the contrast
patterns of the reference and the distorted patch, and let
$\sigma_{c,a}$ and $\sigma_{c,b}$ be their RMS contrasts. Let~the two
patches have the same mean luminance. By~the
deviation~(\ref{eq:dev}), the variances $\sigma_a^2$ and $\sigma_b^2$
of the pixel values are the squared RMS contrasts $\sigma_{c,a}^2$
and $\sigma_{c,b}^2$ multiplied by $(\Vb/\gb)^2$, and the covariance
$\sigma_{ab}$ is the average $\E[c_ac_b]$ multiplied by the same
factor. Dividing~the numerator and the denominator of the variance
factor by this factor gives
\begin{equation}
\frac{2\sigma_{ab}+C_2}{\sigma_a^2+\sigma_b^2+C_2}
\approx\frac{2\,\E[c_ac_b]+c_t^2}{\sigma_{c,a}^2+\sigma_{c,b}^2+c_t^2},
\label{eq:vf}
\end{equation}
where the constant is written as $C_2=(K_2V_w)^2$, and
\begin{equation}
c_t=\frac{\gb\,K_2V_w}{\Vb}.
\label{eq:ct}
\end{equation}
We~note that the pixel values have dropped out of the right side of
formula~(\ref{eq:vf}). The~variance factor compares the
contrast patterns of the two patches, and the constant $K_2$ enters
as the number $c_t$, in units of RMS contrast.
We~call the number $c_t$ the \emph{contrast threshold} of the variance
factor for the following reason. The~amount by which the right side
of formula~(\ref{eq:vf}) falls short of $1$ is
\begin{equation}
1-\frac{2\,\E[c_ac_b]+c_t^2}{\sigma_{c,a}^2+\sigma_{c,b}^2+c_t^2}
=\frac{\E[(c_a-c_b)^2]}{\sigma_{c,a}^2+\sigma_{c,b}^2+c_t^2}.
\label{eq:loss}
\end{equation}
It~is the energy of the difference of the two patterns, divided by the
energy of the patterns plus the threshold squared. The~energy of the
difference satisfies
$\E[(c_a-c_b)^2]\le2(\sigma_{c,a}^2+\sigma_{c,b}^2)$.
When~the RMS contrasts of the two patches are small against the
threshold, the amount~(\ref{eq:loss}) is therefore small, whatever the
two patterns are. When~they are large, the same difference lowers the
factor less on a patch of higher contrast. This~is the form of a
contrast-masking model, a model of how a pattern hides a difference
superimposed on it. The~threshold $c_t$, its semi-saturation constant,
is the contrast at which the masking sets in. The~SSIM paper notes
that its contrast comparison is consistent with contrast masking
(Section~III-B of~\cite{wang2004ssim}). Formula~(\ref{eq:loss})
states in which quantity and with which constant.

Formula~(\ref{eq:ct}) is the first-order solution of an exact
equation. Compare~a patch $a$ with a flat patch $b$ of the same mean.
The~variance factor is then $C_2/(\sigma_a^2+C_2)$, which is one half
exactly when $\sigma_a=K_2V_w$. Let~the patch $a$ be a pattern of
two luminance levels, $\Lb(1+c)$ on one half of the patch and
$\Lb(1-c)$ on the other, whose RMS contrast is $c$. The~standard
deviation of its pixel values is half the difference of the two pixel
values, and the threshold is the root $c_t$ of the equation
\begin{equation}
\frac{f^{-1}\big(\Lb(1+c_t)\big)-f^{-1}\big(\Lb(1-c_t)\big)}{2}=K_2V_w.
\label{eq:exact}
\end{equation}
The~root differs from formula~(\ref{eq:ct}) by a relative amount of
order $c_t^2$. With~the original constant the difference is less than
$5$ percent at mean luminances from $10$~cd/m$^2$ up, for the five
displays of Figure~\ref{fig:displays}.

\paragraph{The mean factor.} Let~$\Lb_a$ and $\Lb_b$ be the mean
luminances of the reference and the distorted patch. The~difference of
the logarithms of the two mean luminances is
\begin{equation}
\delta=\ln\frac{\Lb_b}{\Lb_a}.
\label{eq:delta}
\end{equation}
For~a small difference $\delta$, the same steps as in
formulas~(\ref{eq:expand}) and~(\ref{eq:dev}) give the difference of
the means of the pixel values of the two patches,
$\mu_b-\mu_a\approx(\Vb/\gb)\,\delta$.
The~pixel value $\Vb$ and the point gamma $\gb$ are taken between the
two means. The~amount by which the mean factor falls short of $1$ is then
\begin{equation}
1-\frac{2\mu_a\mu_b+C_1}{\mu_a^2+\mu_b^2+C_1}
=\frac{(\mu_b-\mu_a)^2}{(\mu_b-\mu_a)^2+2\mu_a\mu_b+C_1}
\approx\frac{\delta^2}{\delta^2+\delta_t^2},
\label{eq:mloss}
\end{equation}
where
\begin{equation}
\delta_t=\gb\,\sqrt{2+\frac{C_1}{\Vb^2}}.
\label{eq:tol}
\end{equation}
The~mean factor compares the logarithms of the mean luminances of the
two patches. We~call the number $\delta_t$ the \emph{tolerance} of the
mean factor. Where~the term $C_1/\Vb^2$ is negligible, the tolerance is
$\sqrt2\,\gb$. With~the original constant this term is negligible
unless both patches are next to black: it reaches $2$ only where the
pixel value $\Vb$ falls below $2$ of $255$.

\paragraph{The SDR display.} On~an SDR display without a black level,
the point gamma is the display gamma $\gamma_d$ at every pixel value,
and the pixel value of the mean luminance is
$\Vb=V_w(\Lb/L_w)^{1/\gamma_d}$.
The~contrast threshold~(\ref{eq:ct}) is then
\begin{equation}
c_t=\gamma_d\,K_2\Big(\frac{L_w}{\Lb}\Big)^{1/\gamma_d}.
\label{eq:ctsdr}
\end{equation}
With~the original constant and $\gamma_d=2.2$ it is $0.066$ at white.
It~rises as the mean luminance falls, to $0.19$ at one tenth of the
luminance of white and to $0.54$ at one hundredth, at a rate set by
the display gamma. The~tolerance of the mean factor is
$\sqrt2\,\gamma_d$, which is $3.1$ in logarithmic units, at every
luminance. A~difference of the mean luminances by a factor of two
lowers the mean factor by $5$ percent.

\section{The constants for a given display}
\label{sec:constants}

The~contrast threshold~(\ref{eq:ct}) and the tolerance~(\ref{eq:tol}) of
the mean factor depend on the display, through its point gamma. The~original
constants were chosen for SDR content~\cite{wang2004ssim}, whose
reference white is $100$~cd/m$^2$~\cite{bt2035}. We~therefore take as
the \emph{reference display} an SDR display with the gamma
$\gref=2.2$, white at $\Lref=100$~cd/m$^2$ and no black level.
Its~contrast threshold is formula~(\ref{eq:ctsdr}), and the tolerance of
its mean factor is $\sqrt2\,\gref$.

\begin{figure}[t]
\centering
\includegraphics[width=\textwidth]{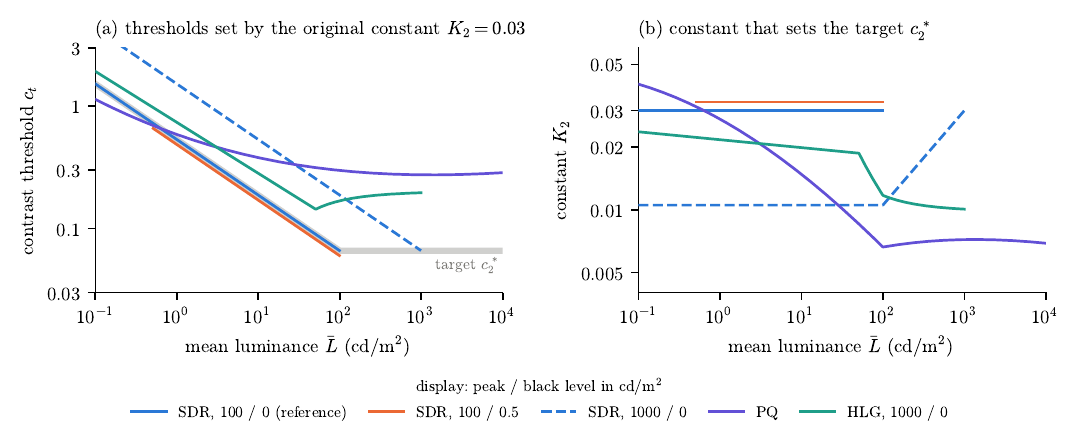}
\caption{(a) The~contrast threshold~(\ref{eq:ct}) that the original
constant sets on the five displays of Figure~\ref{fig:displays}, with
the target~(\ref{eq:target}) as a grey band. (b) The~constant $K_2$
that sets this target on them, by formula~(\ref{eq:C2}).}
\label{fig:constants}
\end{figure}

Figure~\ref{fig:constants}(a) draws the threshold~(\ref{eq:ct}) that
the original constant sets on the five displays of
Figure~\ref{fig:displays}. At~a mean luminance of $100$~cd/m$^2$ it
is $0.066$ on the reference display, $0.060$ on the same display with
a black level of $0.5$~cd/m$^2$, $0.19$ on an SDR display with white
at $1000$~cd/m$^2$, $0.17$ under HLG and $0.30$ under PQ, which is
$4.5$ times the threshold of the reference display. Under~PQ and HLG
it changes little above $100$~cd/m$^2$.

\paragraph{The rule.} We~choose the constants for another display so
that a patch has the contrast threshold that the original constants
set on the reference display at the same mean luminance.
The~constants are therefore set patch by patch, from the pixel value
$\Vb$ of the mean luminance of the patch. The~target is the
threshold~(\ref{eq:ctsdr}) of the reference display.
The~reference display shows no luminance above its white $\Lref$.
For~higher luminances the target is held at its value at white.
The~target is therefore
\begin{equation}
c_k^*(\Lb)=\gref\,K_k\Big(\frac{\Lref}{\min(\Lb,\Lref)}\Big)^{1/\gref},
\qquad k=1,2,
\label{eq:target}
\end{equation}
where $\gref=2.2$ is the gamma and $\Lref=100$~cd/m$^2$ is the white of
the reference display.

Equating~the threshold~(\ref{eq:ct}) to the target gives the constant
of the variance factor,
\begin{equation}
C_2=\Big[c_2^*(\Lb)\,\frac{\Vb}{\gb}\Big]^2.
\label{eq:C2}
\end{equation}
The~mean luminance $\Lb=f(\Vb)$ and the point gamma
$\gb=\gamma(\Vb)$ follow from the transfer characteristic of the
display (Table~\ref{tab:displays}). Equating~the tolerance~(\ref{eq:tol}) to its value on the reference
display gives
the constant of the mean factor,
\begin{equation}
C_1=\Big[c_1^*(\Lb)\,\frac{\Vb}{\gb}\Big]^2
+2\Vb^2\max\Big\{\Big(\frac{\gref}{\gb}\Big)^2-1,\,0\Big\}.
\label{eq:C1}
\end{equation}
The~second term of formula~(\ref{eq:C1}) is present where the point
gamma of the display is below the gamma of the reference display, as
it is on a display with a black level. Where~the point gamma is above
it, as under PQ and HLG at all but the lowest luminances, the mean
factor is more tolerant than on the reference display, and no
positive constant changes this.

Formulas~(\ref{eq:C2}) and~(\ref{eq:C1}) hold to first order in the
contrast, as formula~(\ref{eq:ct}) does. The~exact constant $K_2$
follows from equation~(\ref{eq:exact}) with the target $c_2^*$ in
place of the threshold $c_t$. The~display is the one on
which the content is assumed to be seen: the mastering display or the
display of the viewer.

To~compute the constants~(\ref{eq:C2}) and~(\ref{eq:C1}), we
approximate the pixel value $\Vb$ of the mean luminance by the average
of the means $\mu_a$ and $\mu_b$ of the pixel values of the two
patches,
\begin{equation}
\Vb\approx\frac{\mu_a+\mu_b}{2}.
\label{eq:vbar}
\end{equation}
By~the expansion~(\ref{eq:expand}), the error of
formula~(\ref{eq:vbar}) is of second order in the contrast.

\paragraph{Procedure.} For~one pair of patches, the computation is the
following.
\begin{enumerate}
\setlength{\itemsep}{0pt}
\item Compute~the means $\mu_a$ and $\mu_b$, the variances and the
covariance of the pixel values, as in SSIM, and the pixel value $\Vb$
by formula~(\ref{eq:vbar}).
\item Find~the mean luminance $\Lb=f(\Vb)$ and the point gamma
$\gb=\gamma(\Vb)$ of the display from Table~\ref{tab:displays}.
\item Compute~the targets $c_1^*(\Lb)$ and $c_2^*(\Lb)$ by
formula~(\ref{eq:target}).
\item Compute~the constants $C_2$ and $C_1$ by
formulas~(\ref{eq:C2}) and~(\ref{eq:C1}).
\item Evaluate~the metric~(\ref{eq:ssim}) with these constants.
\end{enumerate}
The~score of an image is the average over its patches, as in SSIM.
The~constants depend on the two patches only through the pixel
value $\Vb$.
In~practice, steps~2 to~4 can be implemented as two look-up tables,
$C_1(\Vb)$ and $C_2(\Vb)$, computed once for the display.

\paragraph{SDR displays.} For~an SDR display with the gamma
$\gref$, the peak luminance $L_w$ and the black level $L_b$, the
point gamma of Table~\ref{tab:displays} turns
formulas~(\ref{eq:C2}) and~(\ref{eq:C1}) into
\begin{equation}
C_2=K_2^2\,V_w^2\,\max(\vb+v_0,\,\kappa)^2
\label{eq:C2sdr}
\end{equation}
and
\begin{equation}
C_1=K_1^2\,V_w^2\,\max(\vb+v_0,\,\kappa)^2+2V_w^2\,v_0\,(2\vb+v_0),
\label{eq:C1sdr}
\end{equation}
where $\vb=(\mu_a+\mu_b)/(2V_w)$ is the normalised average of the two means,
$v_0$ is the offset of Table~\ref{tab:displays}, and
\begin{equation}
\kappa=(1+v_0)\Big(\frac{\Lref}{L_w}\Big)^{1/\gref}
\label{eq:kappa}
\end{equation}
is the value of $v+v_0$ at the reference white. These~formulas are
exact. SSIM~with the constants~(\ref{eq:C2sdr})
and~(\ref{eq:C1sdr}) gives the same score as SSIM with the original
constants on the reference display, for the same luminances up to
$\Lref$. For~$L_w=\Lref$ and $L_b=0$ the constants are the original
ones. On~a brighter display, every patch darker than the reference
white gets constants smaller than the original ones by the factor
$(\Lref/L_w)^{2/\gref}$. A~black level raises the constant $C_2$
by the factor $(1+v_0)^2$, which is $1.21$ for a black level of
$0.5$~cd/m$^2$ and a peak of $100$~cd/m$^2$. It~raises the constant
$C_1$ by the second term of formula~(\ref{eq:C1sdr}), which for the
same display is about $200$ times the original constant at black and
about $4100$ times at white.
For~an SDR display with another display gamma,
formulas~(\ref{eq:C2}) and~(\ref{eq:C1}) apply with the point gamma
of Table~\ref{tab:displays}.

\paragraph{PQ and HLG.} For~PQ and HLG, formulas~(\ref{eq:C2})
and~(\ref{eq:C1}) are evaluated with the luminance and the point
gamma of Table~\ref{tab:displays}. PQ~has no parameters, so its
constants are one pair of functions of the pixel value $\Vb$. Above~the reference white the
constants are $C_k=(\gref K_k\Vb/\gb)^2$. These~are the original
constants with the pixel value $\Vb$, multiplied by the
ratio of the reference gamma to the point gamma, in place of the
pixel value of white. Figure~\ref{fig:constants}(b)
draws the constant $K_2$ that sets the target. Under~PQ it is about
$0.007$ from $100$ to $10\,000$~cd/m$^2$, more than four times below
the original value $0.03$. It~rises towards the dark, to $0.015$ at
$10$~cd/m$^2$ and $0.027$ at $1$~cd/m$^2$.

\paragraph{Content given as luminance.} For~content given as
luminance, the same thresholds are obtained without the transfer
characteristic of a display. The~luminance is encoded for the
reference display, $v=(L/\Lref)^{1/\gref}$, with values above $1$
for luminances above $\Lref$, and SSIM is computed with the
constants~(\ref{eq:C2sdr}) and~(\ref{eq:C1sdr}) for $v_0=0$ and
$\kappa=1$.

\paragraph{Perceptually uniform encodings.} The~established way to
apply SSIM to HDR content is to re-encode the luminance with a
perceptually uniform encoding~\cite{aydin2008pu,mantiuk2021pu21} and
to compute SSIM with the original constants on the result. In~the
terms of this paper, such an encoding is one more transfer
characteristic. The~encoding PU21~\cite{mantiuk2021pu21} maps
$100$~cd/m$^2$ to the value $256$ and is used with $V_w=256$.
By~formula~(\ref{eq:ct}), the threshold that the original constant sets
on it is $0.12$ at $100$~cd/m$^2$, $1.8$ times that of the reference
display, $0.10$ above $1000$~cd/m$^2$ and $0.31$ at $1$~cd/m$^2$.
The~rule of this section needs no re-encoding. It~sets the constants
for the pixel values in which the content is given.

\section{Implementation and test}
\label{sec:impl}

The~accompanying implementation~\cite{hdrssim} is a
library and a command-line tool in C. The~library functions follow
the formulas. They~compute, in floating point, the transfer
characteristics and the point gammas of Table~\ref{tab:displays}, the
constants by formulas~(\ref{eq:C2}) to~(\ref{eq:kappa}), and SSIM by the
procedure of Section~\ref{sec:constants}. The~tool compares two images or videos,
given as pixel values for an SDR display, PQ or HLG, or as luminance,
and prints SSIM with the constants for the display and with the
original ones.

The~test uses the Unified Photometric Image Quality data set
UPIQ~\cite{upiq}, which puts four subjectively rated image sets on one
scale of just-objectionable differences (JOD).
TID2013~\cite{tid2013} and LIVE~\cite{live2006} are SDR sets, with
$3000$ and $779$ images. They~are 8-bit full-range images for a
display with the gamma $2.2$, a peak of $100$~cd/m$^2$ and an additive
black level of $0.5$~cd/m$^2$, for which the point gamma is
$\gamma_d(1-L_b/L)$. The~sets of Narwaria et
al.~\cite{narwaria2013} and of Korshunov et
al.~\cite{korshunov2015} are HDR sets, with $140$ and $240$ images,
stored as floating-point values in cd/m$^2$ for a display with a peak
of $4000$~cd/m$^2$. We~encode the luminance of these images with PQ and
with HLG for that display. HLG~clips $0.2$ percent of the pixels.
The~HDR experiments use floating-point pixel values, without
quantisation.

SSIM~is computed on the luma of the 8-bit SDR images and on the
floating-point PQ and HLG values of the HDR images, with the original
constants and with the constants~(\ref{eq:C2}) and~(\ref{eq:C1}) for
the display of each set. Table~\ref{tab:upiq} gives the Spearman rank
correlations with the subjective scores. For~comparison it also has
SSIM on the luminance encoded for the reference display, SSIM on PU21
values~\cite{mantiuk2021pu21}, and the best single constants $K_2$ of a
sweep from $0.003$ to $0.12$, with the mean factor and without it.
The~package~\cite{hdrssim} holds the scores of all images and a program
that prints Table~\ref{tab:upiq}.

\begin{table}[t]
\caption{Spearman~rank correlation with the subjective scores of
UPIQ, for each data set and for the two sets of each dynamic range
pooled, and root-mean-square error (RMSE) on the JOD scale after a
logistic fit for the pooled sets. The~constants of the rule are
formulas~(\ref{eq:C2}) and~(\ref{eq:C1}) for the display of each set.
The~rows with a stated value of the constant $K_2$ have the best single
constants.}
\label{tab:upiq}
\centering
\small
\begin{tabular}{@{}lcccc@{}}
\toprule
SDR sets & TID2013 & LIVE & pooled & RMSE \\
\midrule
SSIM on 8-bit luma, original constants & 0.636 & 0.905 & 0.713 & 1.038 \\
SSIM on 8-bit luma, constants of the rule & 0.643 & 0.906 & 0.718 & 1.034 \\
SSIM on luminance encoded for the reference display & 0.645 & 0.906 & 0.719 & 1.035 \\
SSIM on PU21 values~\cite{mantiuk2021pu21}, original constants & 0.635 & 0.903 & 0.712 & 1.037 \\
SSIM on 8-bit luma, $K_2=0.06$ & 0.646 & 0.893 & 0.720 & 1.060 \\
\midrule
HDR sets & Narwaria & Korshunov & pooled & RMSE \\
\midrule
SSIM on PQ values, original constants & 0.557 & 0.908 & 0.660 & 0.483 \\
SSIM on PQ values, constants of the rule & 0.688 & 0.910 & 0.745 & 0.440 \\
SSIM on HLG values, original constants & 0.485 & 0.893 & 0.654 & 0.483 \\
SSIM on HLG values, constants of the rule & 0.607 & 0.911 & 0.720 & 0.454 \\
SSIM on luminance encoded for the reference display & 0.560 & 0.912 & 0.717 & 0.451 \\
SSIM on PU21 values, original constants & 0.594 & 0.925 & 0.722 & 0.450 \\
SSIM on PQ values, $K_2=0.005$, no mean factor & 0.805 & 0.922 & 0.827 & 0.373 \\
SSIM on HLG values, $K_2=0.0075$, no mean factor & 0.771 & 0.923 & 0.814 & 0.385 \\
SSIM on PU21 values, $K_2=0.015$, no mean factor & 0.786 & 0.926 & 0.824 & 0.377 \\
\bottomrule
\end{tabular}
\end{table}

\paragraph{HDR content.} With~the constants of the rule, the rank
correlation on the pooled HDR sets rises from $0.660$ to $0.745$ on PQ
values and from $0.654$ to $0.720$ on HLG values. The~$95$ percent
confidence intervals of the two gains, found by resampling the images,
run from $0.06$ to $0.11$ and from $0.05$ to $0.08$. Most~of the
gain is in the set of Narwaria et al. SSIM~on PU21 values reaches
$0.722$. The~constants of the rule bring SSIM on PQ and HLG values to
that level with no re-encoding.

\paragraph{SDR content.} On~the SDR sets the constants of the rule
differ from the original ones only through the black level of the
display. The~rank correlation rises from $0.713$ to $0.718$.
The~best single constant, $K_2=0.06$, gives $0.720$.

\paragraph{Test of the derivation.} With~the constants of the rule the
contrast threshold~(\ref{eq:ct}) is the same in every encoding.
Without~the mean factor, SSIM should then agree with the subjective scores
equally well in every encoding. The~rank correlation without the mean
factor is $0.782$ on PQ values, $0.785$ on HLG values and $0.784$ on
the luminance encoded for the reference display. With~the original
constants it is $0.723$ on PQ values and $0.728$ on HLG values.

The~last three rows of Table~\ref{tab:upiq} have the best single
constants $K_2$ without the mean factor. On~PQ, HLG and PU21 values, these
constants differ by a factor of three.
By~formula~(\ref{eq:ct}) they set nearly one threshold, between $0.044$
and $0.061$ from $100$~cd/m$^2$ to the peak of $4000$~cd/m$^2$.
The~rule sets $0.066$ in this range. The~three constants of these rows are
fitted to the HDR sets. The~constants of the rule are not, and without
the mean factor give lower correlations.

\section{Conclusions}

SSIM~compares a reference image with a distorted one, patch by patch.
It~is computed on pixel values, as the product of a mean factor and a
variance factor. A~display turns pixel values into luminance by its
transfer characteristic. This~paper has shown what the two factors
compute in terms of that luminance. The~mean factor compares the mean
luminances of the two patches on a logarithmic scale. The~variance
factor compares the luminance contrasts of the two patches, the
relative deviations of the luminance from its local mean, against a
contrast threshold. The~threshold is the constant $K_2$ of SSIM,
multiplied by the point gamma of the display and divided by the mean
pixel value relative to white. The~point gamma is the slope of the
transfer characteristic on logarithmic axes. The~same constant
therefore sets different thresholds on different displays.

This~paper has also given formulas for the constants that set the same
contrast thresholds on every display: those that the constants of the
SSIM paper set on an SDR display with the gamma $2.2$, white at
$100$~cd/m$^2$ and no black level. The~formulas use the transfer
characteristic of the display, its peak luminance and its black level,
and have no parameter fitted to HDR data. In~an implementation of SSIM
only the two constants change: each becomes a function of the mean
pixel value of the patch.

For~HDR content, which commonly uses the SMPTE ST~2084 quantizer (PQ)
or hybrid log-gamma (HLG), these constants make SSIM significantly
more accurate. On~the HDR images of the UPIQ data set, the rank
correlation of SSIM with the subjective scores rises from $0.660$ to
$0.745$ on PQ values and from $0.654$ to $0.720$ on HLG values.

\section*{Acknowledgements}

The~author is grateful to Prof.\ Jona Ball\'e of New York University
for a remark, made in April 2026, that SSIM computes contrasts.
The~observation was not evident to the author at the time, and the work
reported here grew out of the effort to establish whether, and in what
sense, it holds.

\end{document}